# Predicting cross-phase modulation patterns on a continuous-wave seed: a two-wave interference approach

CHRISTOPHE FINOT[*]

*Université Bourgogne Europe, CNRS, Laboratoire Interdisciplinaire Carnot de Bourgogne ICB UMR 6303, 21000 Dijon, France*

[*]*christophe.finot@u-bourgogne.fr*

**Abstract:** We extend the spectral-interference description of self-phase modulation to a continuous-wave seed phase-modulated by a pump pulse through cross-phase modulation. Without walk-off, the seed acquires the phase profile of the self-phase modulation problem, but the two interfering waves carry equal amplitudes. The two-wave model reduces to a parameter-free law that predicts a full-contrast pattern and the positions of its extrema, for Gaussian and hyperbolic-secant pumps. A simplified analysis yields a closed-form expression for the outermost peak, which depends only on the maximum chirp and its curvature. With walk-off, the spectrum remains symmetric and saturates once the pump crosses the seed.

## 1. Introduction

Cross-phase modulation (XPM) is the nonlinear phase shift that an intense pump wave imprints on a co-propagating weaker wave through the Kerr effect [1,2]. It was first observed as an induced spectral broadening in bulk glass in 1986 [3] and in optical fibers in 1987 [4,5]. Although XPM is often regarded as a detrimental effect that degrades the quality of wavelength-division multiplexed communications [6], it has also been successfully exploited, in particular as a central tool of all-optical signal processing. It has thus given rise to a plethora of applications: wavelength conversion [7,8], format conversion [9], demultiplexing [10], temporal retiming [11], optical regeneration [12], optical sampling [13,14], temporal imaging [15,16], or pulse compression [17–20]. It can also be used to transfer a level of phase modulation that cannot be easily reached with usual integrated phase modulators [21]. When the pump is pulsed, the time-varying phase shift transfers its intensity profile onto the instantaneous frequency of the probe, which leads to spectral broadening and, for strong modulation, to a characteristic oscillatory spectrum.

In a previous work [22], we proposed to interpret the oscillatory structure of spectra broadened by self-phase modulation (SPM) as a spectral interference effect. For bell-shaped pulses, a given instantaneous frequency is reached at two distinct instants, whose contributions to the Fourier integral add up in or out of phase [23,24]. This picture led to simple analytical rules for the positions of the spectral extrema and of the outermost peak. The same idea had first been developed for a sinusoidally phase-modulated continuous wave [25].

Here we apply this approach to a continuous-wave (CW) seed modulated by XPM from a Gaussian pump pulse. We first consider the simplest configuration, with neither dispersion nor walk-off between pump and seed, and then include walk-off. Under these conditions the seed experiences exactly the phase profile of the SPM problem, so that the geometric construction of [22] can be reused unchanged. The amplitude of the seed is, however, constant in time. The two interfering waves therefore carry equal weights, which makes the spectral pattern simpler and of higher contrast than in the SPM case.

After introducing the configuration and the modulated spectrum of the seed, we show how the two-wave picture of [22] carries over to XPM and follow the resulting pattern as the XPM-induced phase grows. This leads naturally to a closed-form estimate of the outermost spectral peak. We then turn to a hyperbolic-secant pump, let the pump walk off from the seed, and close with the limits of the approach.

## 2. Situation under investigation

We consider a weak CW seed of power $P_s$ and a pump pulse of peak power $P_p$ and normalized intensity profile $P(t)$, co-propagating in a single-mode fiber. The seed power is low enough for its own SPM and its XPM on the pump to be neglected. We assume that the fiber length is much shorter than the dispersion length of the pump and than the walk-off length between pump and seed (the latter assumption is relaxed in Section 6). The pump profile is then unchanged along the fiber, and the seed envelope $\psi_s(z, t)$ evolves as

$$\frac{\partial \psi_s}{\partial z} = i \gamma_X P_p P(t) \psi_s, \tag{1}$$

where $t$ is the retarded time and $\gamma_X$ is the XPM coefficient. For co-polarized waves of close wavelengths, $\gamma_X = 2\gamma$, where $\gamma$ is the Kerr coefficient of the fiber [1]. Other situations only change this prefactor. For orthogonal linear polarizations in an isotropic or highly birefringent fiber, $\gamma_X = (2/3)\gamma$, and for circularly polarized waves, whether co- or counter-rotating, $\gamma_X = (4/3)\gamma$ [1,26]. All XPM results then carry over with the corresponding coefficient, provided the coherent four-wave-mixing term coupling the two orthogonal components is negligible [17]. In long fibers with randomly varying birefringence, the coefficients are averaged over the polarization states, e.g., the same factor 8/9 as for SPM, giving $\gamma_X = (8/9) \cdot 2\gamma = 16\gamma/9$ for co-polarized waves whose polarization states evolve together along the fiber [27]. The solution is

$$\psi_s(z,t) = \sqrt{P_s} \exp\left[ i B_X P(t) \right], \qquad B_X = \gamma_X P_p L_{\text{eff}}, \tag{2}$$

where $B_X$ is the maximum XPM-induced phase shift, reached at the pump center, and $L_{\text{eff}}$ is the effective length accounting for loss or gain. We focus on a Gaussian pump, $P(t) = \exp(-t^2/T_0^2)$.

The seed phase is thus identical to the SPM phase $B \cdot P(t)$ of [22], with $B$ replaced by $B_X$. The only difference lies in the amplitude: the seed amplitude is constant, whereas the amplitude of a pulse undergoing SPM follows $\sqrt{P(t)}$.

A CW seed has a spectral component at $\omega = 0$ that is not entirely transferred to the sidebands: the parts of the seed far from the pump keep their original frequency. This residual line carries no information on the modulation process and is excluded from our analysis. We therefore define the modulated spectrum of the seed as

$$S_X(\omega) = \left| \int_{-\infty}^{+\infty} \left( e^{i B_X P(t)} - 1 \right) e^{i \omega t} \, dt \right|^2. \tag{3}$$

For $\omega \neq 0$, $S_X(\omega)$ coincides with the spectrum of the seed, since subtracting 1 only removes a Dirac component at $\omega = 0$. In an experiment, this corresponds to the newly generated spectral components, which can be isolated, for instance, with a notch filter. In the following, $S_X(\omega)$ is evaluated numerically and serves as the reference.

The instantaneous frequency of the seed is $\delta\omega(t) = -B_X \, dP/dt$. For the Gaussian pump,

$$\delta\omega(t) = \frac{B_X}{T_0} H_1\left( \frac{t}{T_0} \right) P(t), \tag{4}$$

which reaches its maximum $\omega_m = \sqrt{2} \, e^{-1/2} \, B_X / T_0$ at $t_m = T_0/\sqrt{2}$. As $P(t)$ and $\delta\omega(t)$ are even and odd functions of time, respectively, the spectrum is symmetric and we restrict the discussion to $\omega > 0$.

# 3. Two-wave interference model

## *3.1 Interfering instants and phase offset*

As in the SPM case [22], a frequency $\omega_0$ between 0 and $\omega_m$ is reached at two instants $t_1 < t_m < t_2$ on the trailing edge of the pump [Fig. 1(b)]. They are the two real roots of $\delta\omega(t) = \omega_0$ and are given by the main and secondary branches of the Lambert W function:

$$t_1 = t_m \sqrt{-W_0\left[-\left(\frac{\omega_0}{\omega_m}\right)^2 \frac{1}{e}\right]}, \qquad t_2 = t_m \sqrt{-W_{-1}\left[-\left(\frac{\omega_0}{\omega_m}\right)^2 \frac{1}{e}\right]}. \tag{5}$$

The phase offset between the two waves has a linear contribution due to the delay $\Delta t = t_2 - t_1$ and a nonlinear contribution due to XPM:

$$\Delta\varphi_D(\omega_0) = \omega_0 \, \Delta t, \qquad \Delta\varphi_{NL}(\omega_0) = B_X\left[P(t_2) - P(t_1)\right],$$

$$\Delta\varphi_T = \Delta\varphi_D + \Delta\varphi_{NL}. \tag{6}$$

These expressions are those of [22] with $B$ replaced by $B_X$. Geometrically, $-\Delta\varphi_T$ is the area enclosed between $\delta\omega(t)$ and the horizontal line $\delta\omega = \omega_0$ [yellow region in Fig. 1(b)]. It increases monotonically from $-B_X$ at $\omega_0 = 0$ to 0 at $\omega_0 = \omega_m$.

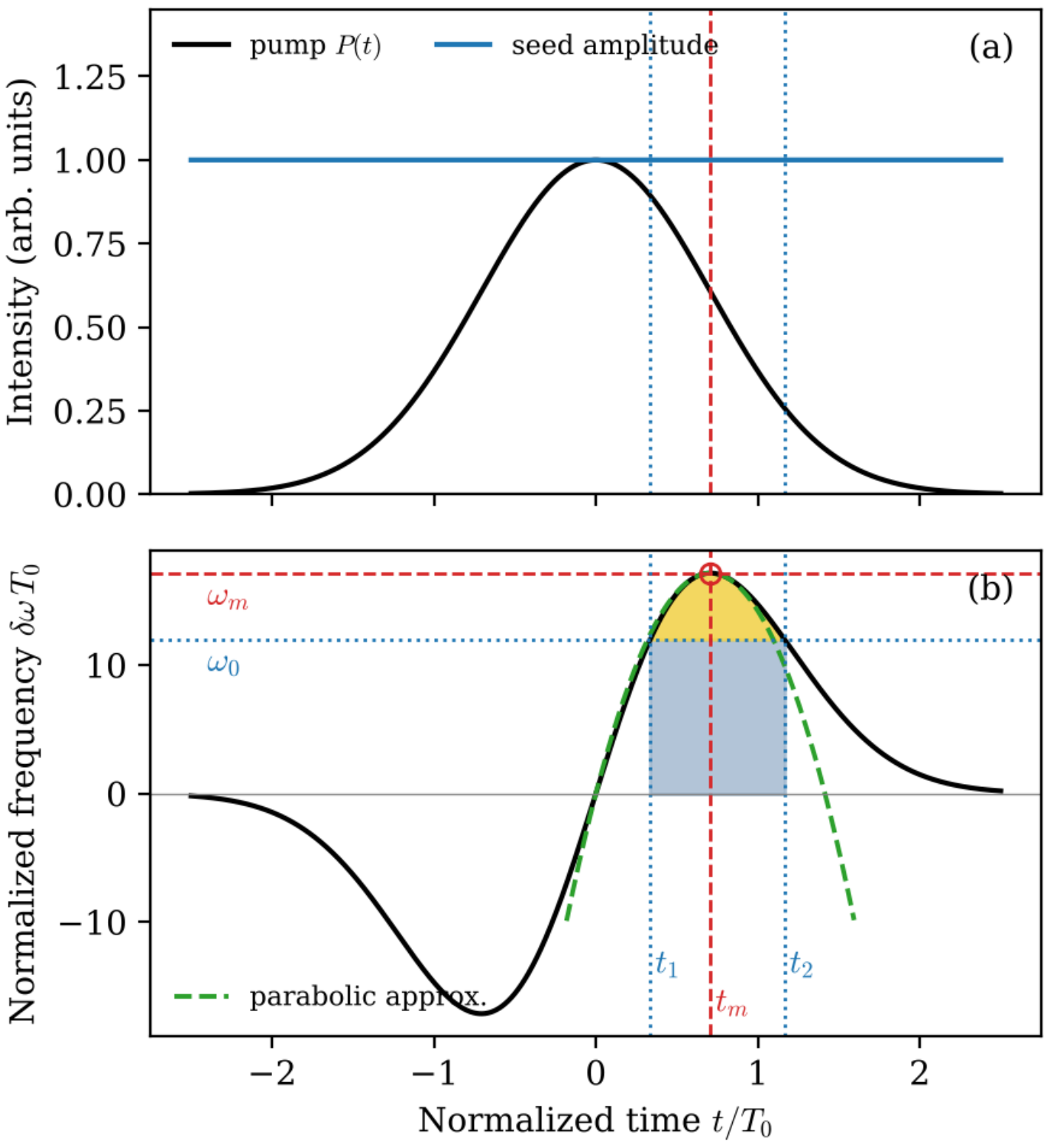

**Fig. 1.** (a) Normalized temporal intensity of the Gaussian pump (black) and amplitude of the CW seed (blue). Note that the seed is much weaker than the pulsed pump. (b) Instantaneous frequency of the seed for $B_X = 20$ rad. For $\omega_0 T_0 = 12$, the instants $t_1$ and $t_2$ are indicated by blue dotted lines, and the gray-blue and yellow areas represent $\Delta\varphi_D$ and $-\Delta\varphi_T$, respectively. The maximum frequency $\omega_m$ is reached at $t_m = T_0/\sqrt{2}$ (red circle), indicated in both panels by a red dashed line. Green dashed line: parabolic approximation of the instantaneous frequency around its maximum used in Section 4, $\delta\omega(t) \simeq \omega_m - (\omega_m/t_m^2)(t - t_m)^2$.

### *3.2 Equal-weight interference*

In SPM, the two interfering waves have intensities $P(t_1)$ and $P(t_2)$, which differ strongly at low frequencies and reduce the contrast of the pattern [22]. For a CW seed, both waves have the same unit amplitude. The interference law, Eq. (11) of [22], becomes free of any weighting factor:

$$I(\omega_0) = 2\left[1 + \cos\left(\Delta\varphi_T(\omega_0) + \frac{\pi}{2}\right)\right] = 2\left[1 - \sin\Delta\varphi_T(\omega_0)\right]. \tag{7}$$

The model therefore predicts full-contrast fringes. Intensity minima, which are now true zeros, occur for

$$\Delta\varphi_T = (2m+1)\pi - \frac{\pi}{2}, \qquad m = -1, -2, \ldots \tag{8}$$

and intensity maxima for

$$\Delta\varphi_T = 2m\pi - \frac{\pi}{2}, \qquad m = 0, -1, -2, \ldots \tag{9}$$

The outermost peak $\omega_M$ corresponds to $m = 0$, i.e., $\Delta\varphi_T(\omega_M) = -\pi/2$. These conditions are identical to Eqs. (12)–(14) of [22]: at equal $B$ and $B_X$, the SPM and XPM patterns have their extrema at the same frequencies.

### *3.3 Comparison with the exact spectrum*

Figure 2(a) compares the two-wave prediction with the exact modulated spectrum $S_X(\omega)$ for $B_X = 20$ rad. Figure 2(b) shows the corresponding SPM case for reference. The model reproduces the oscillatory pattern and the position of the extrema. The three outer extrema are predicted to within 1.2%. The agreement degrades close to $\omega = 0$, a point discussed in Section 7.

The contrast confirms the equal-weight picture. Between $\omega T_0 = 2$ and 12, the ratio of the lowest to the highest spectral intensity is 0.013 for XPM, against 0.069 for SPM. Unlike in SPM, the contrast of the XPM pattern does not decrease toward the center of the spectrum.

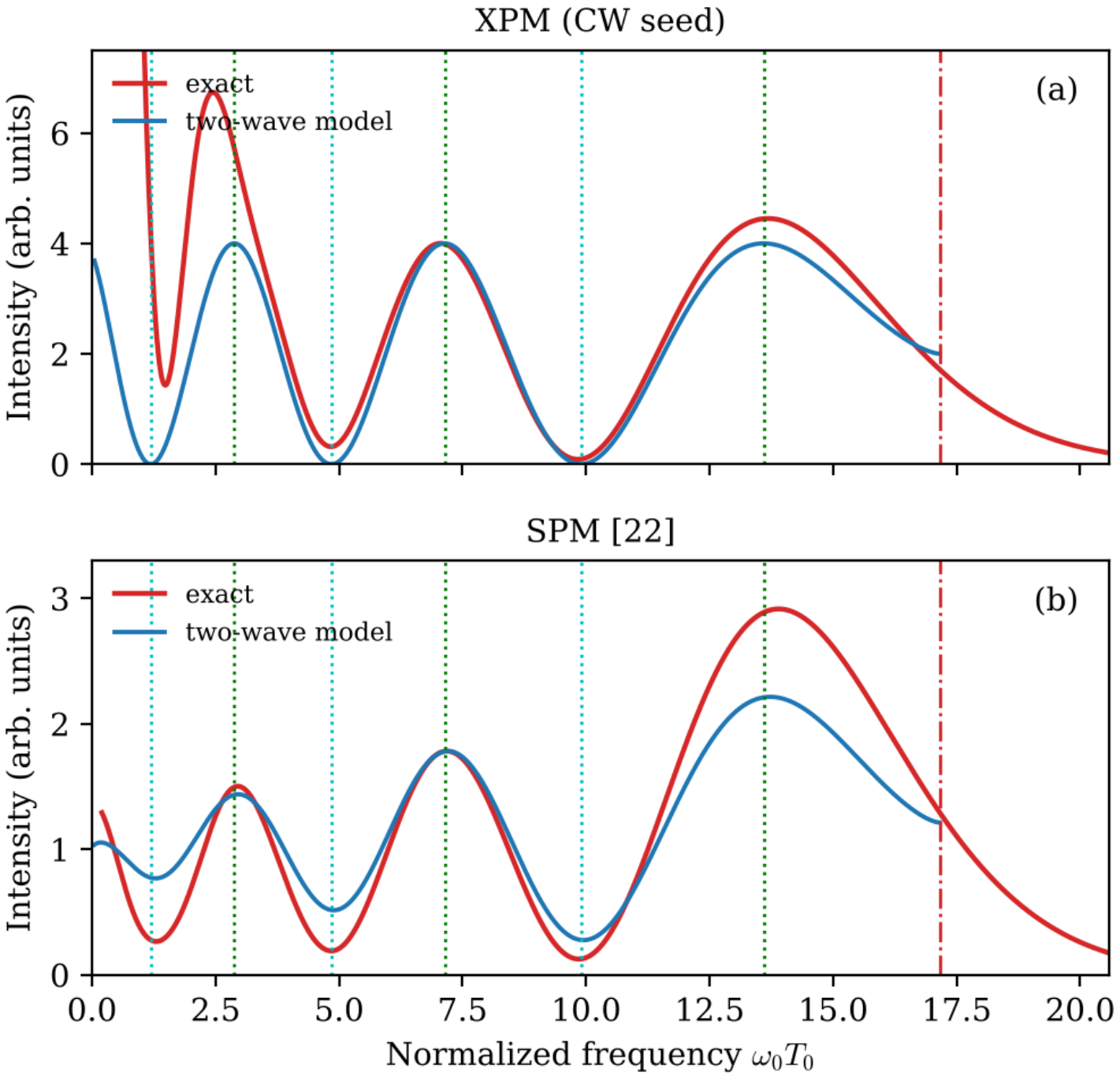

**Fig. 2.** (a) Modulated spectrum of the CW seed $S_X(\omega)$ (red) and two-wave prediction $I(\omega_0)$ (blue) for a Gaussian pump at $B_X = 20$ rad. (b) Same comparison for a Gaussian pulse undergoing SPM at $B = 20$ rad [22]. Green and cyan dotted lines: maxima and minima predicted by the extrema conditions. Red dashed-dotted line: $\omega_m$. The exact spectra are scaled to match the model on the second outermost maximum.

## 4. Evolution with the XPM-induced phase shift and outermost peak

The two-wave model follows the evolution of the spectrum with $B_X$ over the whole range studied (Fig. 3). Both the exact spectrum and the model show a fan of fringes that spread linearly with $B_X$, bounded by $\omega_m \propto B_X$. Each fringe of the exact map is reproduced by the model, except in the low-frequency region discussed in Section 7, where the exact map saturates.

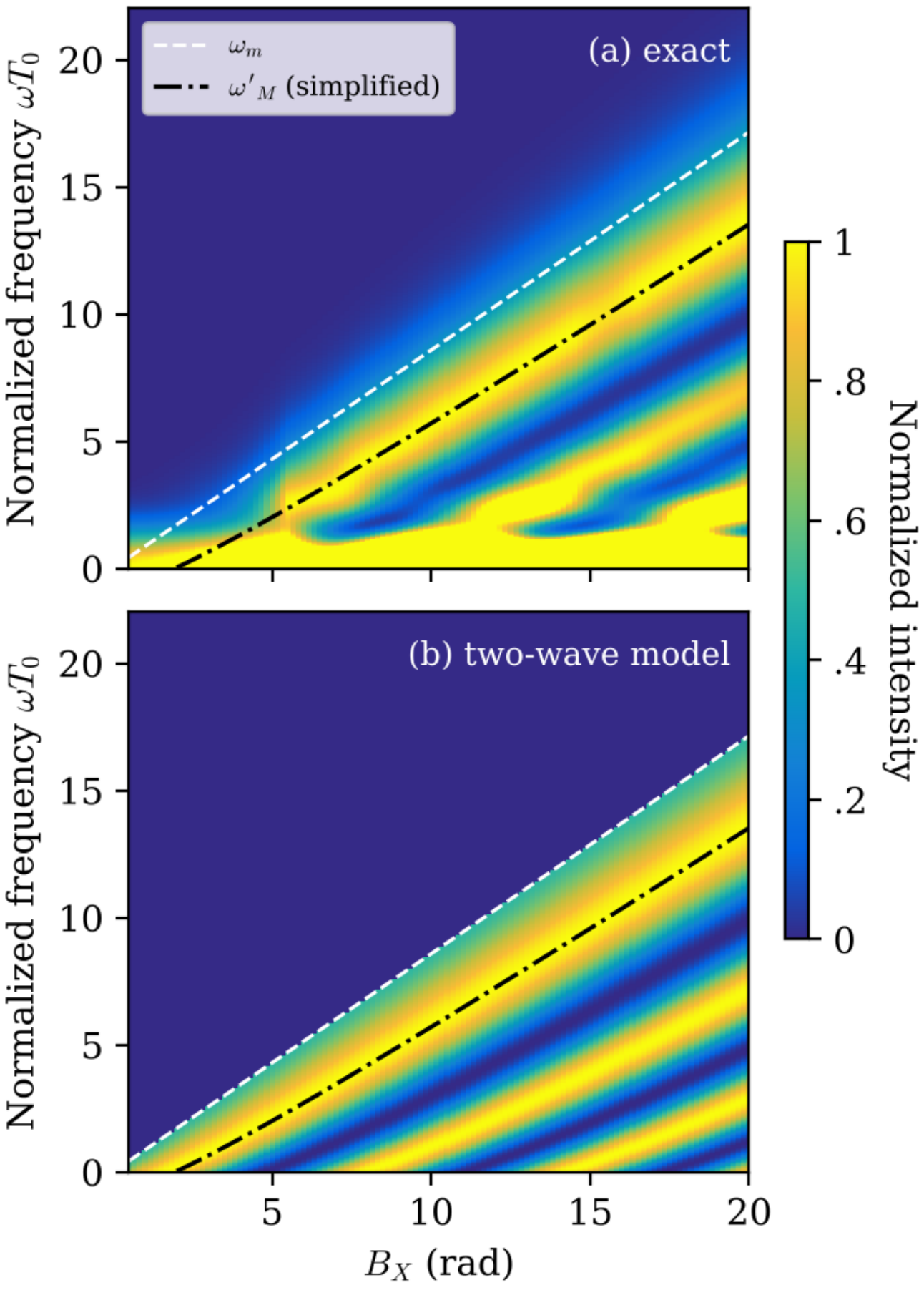

**Fig. 3.** Evolution with $B_X$ of (a) the exact modulated spectrum $S_X(\omega)$ and (b) the two-wave prediction $I(\omega_0)$. White dashed line: maximum instantaneous frequency $\omega_m$. Black dashed-dotted line: simplified prediction $\omega'_M$ of Section 4. Each spectrum is normalized to its maximum above 0.3 $\omega_m$; the color scale gives the normalized intensity.

Since $\Delta\varphi_T$ spans the interval $[-B_X, 0]$, the number of maxima on each side of the spectrum follows directly from the maximum condition:

$$N = \left\lfloor \frac{B_X}{2\pi} + \frac{3}{4} \right\rfloor, \tag{10}$$

a new peak appearing near the center each time $B_X$ crosses $(2N - 3/2)\pi$. We have checked that this counting agrees with the exact spectrum at $B_X = 20$ rad ($N = 3$). At lower $B_X$, the innermost predicted peak is masked by the steep rise of the exact spectrum near $\omega = 0$ (Section 7). It is equivalent to the rule of Cubeddu et al. [24], with the difference that all fringes keep a full contrast here.

The outermost peak deserves particular attention, as it sets the practical extent of the spectrum. Its position is also of direct practical interest: many XPM-based processing schemes, such as wavelength conversion, regeneration or optical sampling, rely on XPM followed by an optical filter that isolates the most frequency-shifted part of the probe spectrum [7,8,12,14]. Figure 4 plots this position together with $\omega_m$. For $B_X$ between 8 and 20 rad, the two-wave model predicts $\omega_M$ to within 2.7% of the exact value, the deviation being largest at low $B_X$. Below about 8 rad, the outermost peak is no longer well separated from the low-frequency part of the spectrum and the prediction becomes unreliable. The ratio $\omega_M/\omega_m$ increases from 0.62 at $B_X$ = 8 rad to 0.80 at $B_X$ = 20 rad. The maximum instantaneous frequency $\omega_m$ therefore significantly overestimates the spectral extent, as already observed for SPM [22]. Centering the filter on the outermost peak, where the spectral density of the shifted components is the highest, rather than on $\omega_m$, improves the efficiency of the process.

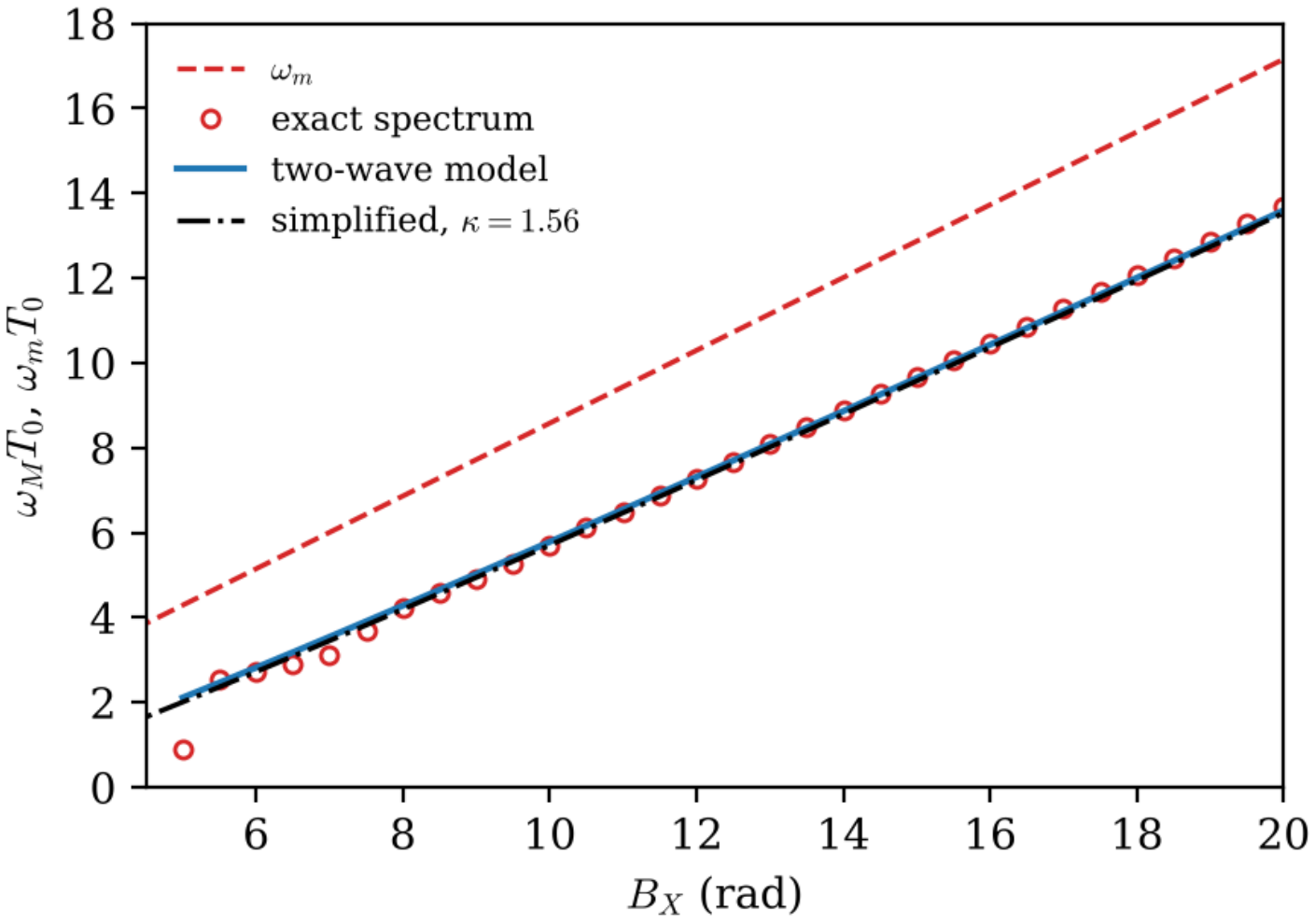

**Fig. 4.** Position of the outermost spectral peak versus $B_X$, together with the maximum instantaneous frequency $\omega_m$ (red dashed): exact spectrum (circles), two-wave model with exact interfering instants (blue), and simplified model of Section 4 with $\kappa = 1.56$ (black dashed-dotted).

A closed-form estimate of the outermost peak follows from a parabolic expansion of the instantaneous frequency around its maximum, as in Section 3.B of [22]:

$$\delta\omega(t) \simeq \omega_m - \frac{\omega_m}{t_m^2}(t - t_m)^2. \tag{11}$$

The interfering instants $t'_1$ and $t'_2$ are then the roots of a quadratic equation, separated by

$$\Delta T' = t'_2 - t'_1 = 2\, t_m \sqrt{\frac{\omega_m - \omega_0}{\omega_m}}. \tag{12}$$

The total phase offset is the opposite of the area of the parabolic segment lying above the line $\delta\omega = \omega_0$. This area is exactly two thirds of the enclosing rectangle, so that

$$\Delta\varphi'_T(\omega_0) = -\frac{2}{3}(\omega_m - \omega_0)\,\Delta T'. \tag{13}$$

Setting $\Delta\varphi'_T = -\pi/2$ gives the position of the outermost peak:

$$\omega'_M = \omega_m - \left(\frac{3\pi}{8}\right)^{2/3} \frac{\omega_m^{1/3}}{t_m^{2/3}}. \tag{14}$$

For the Gaussian pump, $\omega_m\, t_m = e^{-1/2}\, B_X$, and this becomes

$$\omega'_M = \omega_m \left[1 - \left(\frac{3\pi}{8B_X}\right)^{2/3} e^{1/3}\right] \simeq \omega_m \left(1 - 1.56\, B_X^{-2/3}\right). \tag{15}$$

Writing this result as $\omega'_M = \omega_m(1 - \kappa\, B_X^{-2/3})$, with $\kappa = (3\pi/8)^{2/3}\, e^{1/3} \simeq 1.56$ for the Gaussian pump, the correction factor relative to $\omega_m$ scales as $B_X^{-2/3}$, which is the signature of the fold of $\delta\omega(t)$ at $t_m$. For $B_X = 20$ rad, the formula gives $\omega'_M\, T_0 = 13.53$, against 13.68 for the exact spectrum. Over the range $8 \leq B_X \leq 20$ rad, it stays within 1.1% of the exact position (Fig. 4).

## 5. Influence of the pump shape: hyperbolic-secant pump

The two-wave description is not restricted to Gaussian pumps. For a hyperbolic-secant pump, the interfering instants are even given in closed form, and the outermost-peak law keeps the same structure as for the Gaussian pump.

We now take $P(t) = \mathrm{sech}^2(t/T_0)$. The seed phase is $B_X\, \mathrm{sech}^2(t/T_0)$, and its instantaneous frequency reads

$$\delta\omega(t) = \frac{2B_X}{T_0} \tanh\left(\frac{t}{T_0}\right) \mathrm{sech}^2\left(\frac{t}{T_0}\right). \tag{16}$$

As shown for SPM in [22], it reaches its maximum $\omega_m = 4B_X/(3\sqrt{3}\, T_0) \simeq 0.770\, B_X/T_0$ at $t_m = T_0\, \mathrm{atanh}(1/\sqrt{3}) \simeq 0.658\, \mathrm{T}_0$.

With $u = \tanh(t/T_0)$, the condition $\delta\omega(t) = \omega_0$ becomes the cubic equation $u^3 - u + \omega_0 T_0/(2B_X) = 0$. Its two roots in ]0, 1[ follow from the trigonometric solution of the cubic, which here plays the role of the Lambert W function:

$$u_1 = \frac{2}{\sqrt{3}} \cos\left(\frac{\theta}{3} - \frac{2\pi}{3}\right), \qquad u_2 = \frac{2}{\sqrt{3}} \cos\left(\frac{\theta}{3}\right),$$

$$\theta = \arccos\left(-\frac{3\sqrt{3}\, \omega_0\, T_0}{4\, B_X}\right), \tag{17}$$

with $t_{1,2} = T_0\, \mathrm{atanh}(u_{1,2})$. The total phase offset is then fully explicit:

$$\Delta\varphi_T(\omega_0) = \omega_0 T_0 \left[\mathrm{atanh}(u_2) - \mathrm{atanh}(u_1)\right] - B_X \left(u_2^2 - u_1^2\right). \tag{18}$$

The interference law $I(\omega_0) = 2[1 - \sin \Delta\varphi_T(\omega_0)]$ and the extrema conditions of Section 3 apply unchanged, since the CW seed still provides two waves of equal amplitude.

Figure 5(a) compares the two-wave prediction with the exact modulated spectrum for $B_X = 20$ rad. The full-contrast fringes are again well reproduced. The outermost maximum is predicted at $\omega T_0 = 11.99$, in agreement with the exact value 11.99, and the next maximum and minima at 6.00, 8.52 and 3.96, against 5.87, 8.48 and 3.98 for the exact spectrum. As for the Gaussian pump, the agreement degrades near $\omega = 0$, where the exact spectrum rises steeply.

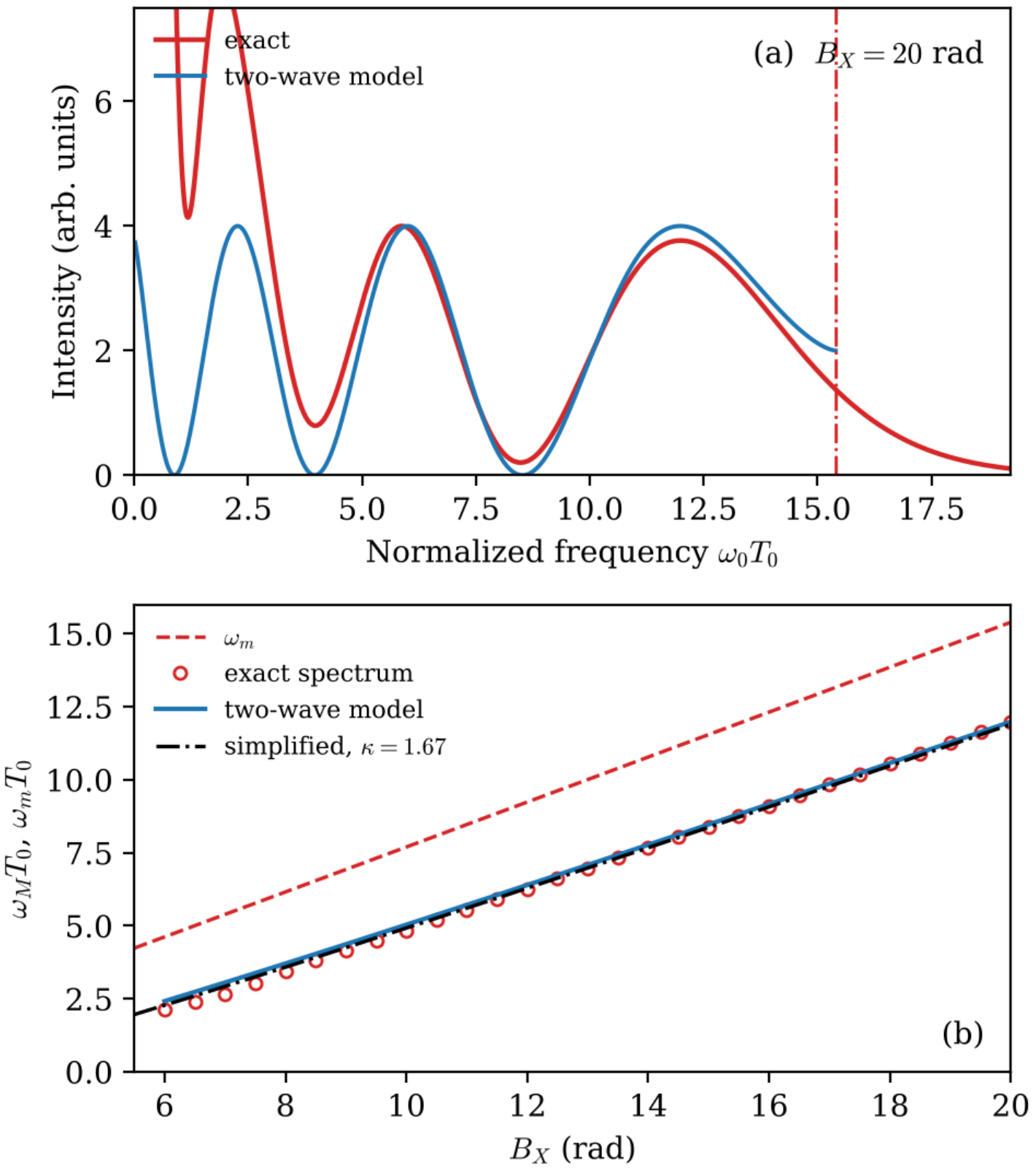

**Fig. 5.** Hyperbolic-secant pump, $P(t) = \text{sech}^2(t/T_0)$. (a) Modulated seed spectrum (red) and two-wave prediction with the explicit interfering instants (blue) for $B_X = 20$ rad; red dashed-dotted line: $\omega_m$. The exact spectrum is scaled as in Fig. 2. (b) Position of the outermost spectral peak versus $B_X$: exact spectrum (circles), two-wave model (blue), simplified model with $\kappa = 1.67$ (black dashed-dotted), together with $\omega_m$ (red dashed).

The curvature of the instantaneous frequency at its maximum is $|\delta\omega''(t_m)| = 4\omega_m/T_0^2$, exactly as for the Gaussian pump. The simplified analysis of Section 4, which only involves $\omega_m$ and this curvature, therefore yields the same expression in terms of $\omega_m$ and $T_0$, in line with the remark made for SPM in [22]:

$$
\begin{aligned}
\omega'_M &= \omega_m - \left(\frac{3\pi}{8}\right)^{2/3} \frac{\left(2\omega_m\right)^{1/3}}{T_0^{2/3}} \\
&= \omega_m \left[1 - \frac{3}{2}\left(\frac{3\pi}{8B_X}\right)^{2/3}\right] \simeq \omega_m \left(1 - 1.67\, B_X^{-2/3}\right).
\end{aligned}
\tag{19}
$$

Only the prefactor $\kappa$ expressed in terms of $B_X$ changes, from 1.56 to 1.67, because $\omega_m$ is a smaller fraction of $B_X/T_0$. Figure 5(b) shows that, for $B_X$ between 12 and 20 rad, the two-wave model and the simplified law predict the outermost peak to within 2.1% and 0.8% of the exact value, respectively. At lower $B_X$ the deviations increase, reaching 8% and 4% at $B_X = 8$ rad, as the outermost fringe merges with the low-frequency part of the spectrum.

# 6. Influence of walk-off

The two-wave model extends directly to a group-velocity mismatch between pump and seed. Walk-off smooths and widens the XPM phase profile until the seed spectrum stops evolving, a regime in which the model remains accurate.

## *6.1 Phase profile with walk-off*

Let $d = 1/v_{g,p} - 1/v_{g,s}$ be the group-velocity mismatch and $L_W = T_0/|d|$ the walk-off length. To first order, $d \simeq \beta_2 (\omega_p - \omega_s)$, where $\beta_2$ is the group-velocity dispersion of the fiber and $\omega_p - \omega_s$ the angular frequency spacing between pump and seed. Experimentally, the walk-off parameter can therefore easily be adjusted by tuning the frequency spacing between the seed and the pump. Walk-off may also originate from the difference in group velocity between the two principal axes of a birefringent fiber, when pump and seed are launched along orthogonal axes. In that case $|d| \simeq \Delta n/c$, where $\Delta n$ is the fiber birefringence, and the XPM coefficient becomes $\gamma_X = (2/3)\gamma$ [28]. The dispersion of each wave and fiber loss are still neglected. In the reference frame of the seed, the pump slides by $d \cdot z$, and the accumulated phase reads

$$\varphi_X(t) = \gamma_X P_p \int_0^L P(t - d\,z)\,dz$$

$$= \frac{\sqrt{\pi}}{2} N_W \left[ \mathrm{erf}\left( \frac{t}{T_0} + \frac{\Lambda}{2} \right) - \mathrm{erf}\left( \frac{t}{T_0} - \frac{\Lambda}{2} \right) \right], \tag{20}$$

where the time origin is centered on the walk-off window, $\Lambda = L/L_W$ is the normalized walk-off and $N_W = \gamma_X P_p L_W$ is the phase accumulated over one walk-off length. The previous parameter is recovered as $B_X = N_W \Lambda$. For $\Lambda \to 0$, $\varphi_X(t)$ tends to $B_X P(t)$, and the results of Sections 3 and 4 apply.

This expression, and the chirp derived from it below, were obtained for pulsed probes in [2,18,29], following the integrated-phase picture introduced by Islam et al. [4]. The result is remarkably simple. The whole effect of walk-off reduces to a moving average: the seed phase is the pump profile convolved with a rectangular window of width $\Lambda T_0$. Two important consequences follow immediately. First, the phase remains an even function of time, so that, in the absence of loss, the seed spectrum stays perfectly symmetric despite the walk-off. Second, the instantaneous frequency takes a particularly transparent form, as the difference of two replicas of the pump profile located at the edges of the walk-off window:

$$\delta\omega(t) = \frac{N_W}{T_0} \left[ P\left( t - \frac{\Lambda T_0}{2} \right) - P\left( t + \frac{\Lambda T_0}{2} \right) \right]. \tag{21}$$

Figure 6 shows how the profiles evolve at fixed $N_W = 10$ rad. As $\Lambda$ increases, the phase develops a central plateau of height $\varphi_X(0) = \sqrt{\pi}\, N_W\, \mathrm{erf}(\Lambda/2)$, and the frequency lobes separate. Each lobe tends to a Gaussian of height $N_W/T_0$. The maximum frequency excursion thus saturates at $\omega_{m,\infty} = \gamma_X P_p/|d|$, independently of the fiber length and of the pump duration, in agreement with the maximum chirp derived in [18,29]. A chirp of the same form was also obtained by Sylvestre et al. for degenerate XPM between the two polarization components of a pulse in a birefringent fiber [28]. They showed that the maximum spectral extent decreases monotonically with the normalized walk-off $L/L_W$ and tends to a limit when $L \gg L_W$, where the cross-phase contribution becomes negligible. Here, the seed being continuous, the saturation instead yields a finite, walk-off-limited frequency excursion. This also contrasts with a pulsed probe, whose XPM-induced broadening vanishes when the pump walks completely through it [4,29]: a CW seed always contains both edges of the walk-off window, so that its spectrum saturates instead of collapsing. Consistently, a symmetric walk-off window was already found to produce a symmetric spectrum [4].

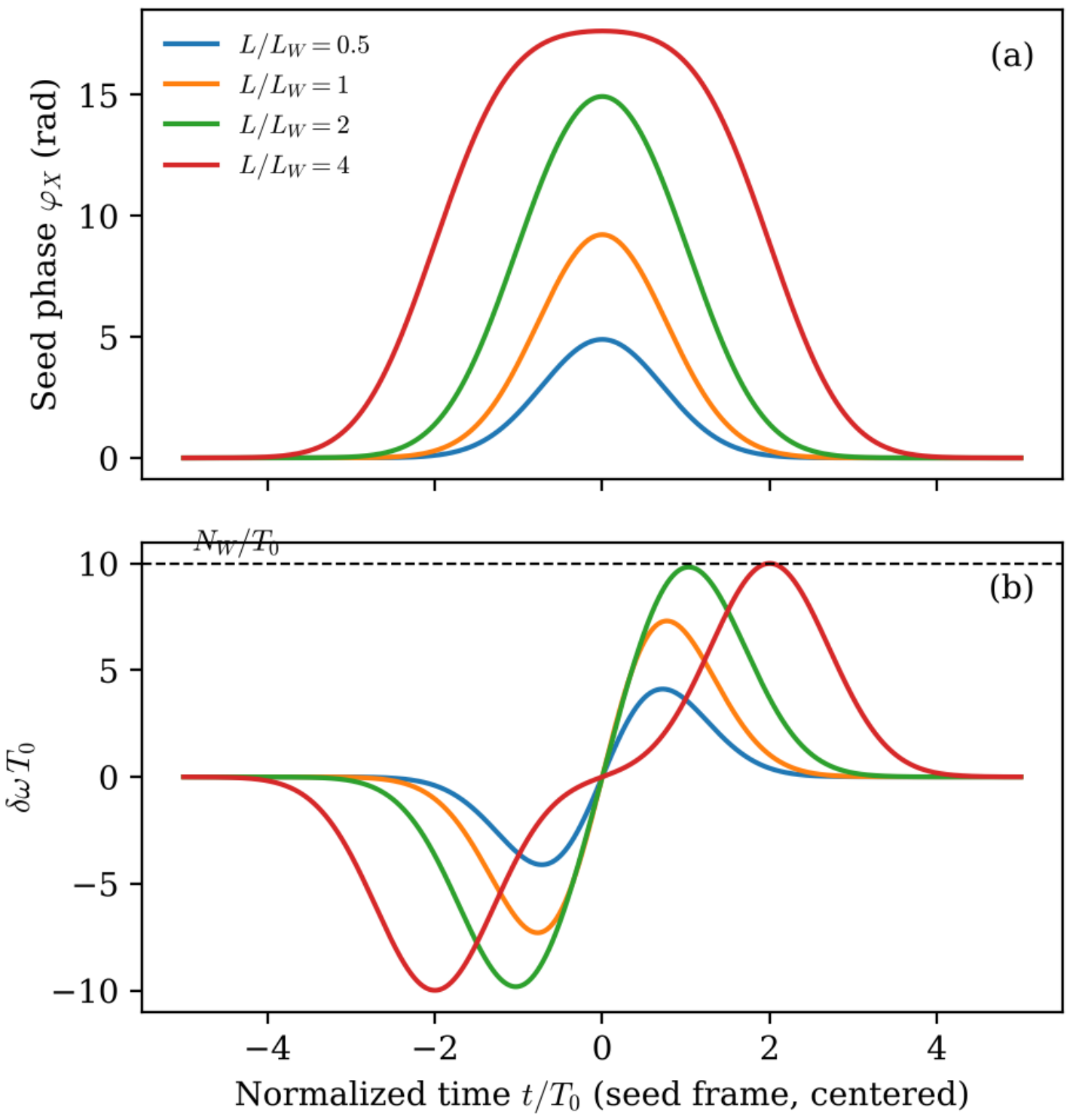

**Fig. 6.** (a) XPM-induced phase and (b) instantaneous frequency of the seed for $N_W = 10$ rad and $L/L_W = 0.5$, 1, 2 and 4. The time origin is centered on the walk-off window. Dashed line: saturated frequency excursion $N_W/T_0$.

### *6.2 Two-wave model*

For every $\Lambda$, $\delta\omega(t)$ has a single maximum $\omega_m$ at $t_m > 0$, so a frequency $0 < \omega_0 < \omega_m$ is still reached at two instants $t_1 < t_m < t_2$. With $\tau = t/T_0$ and $a = \Lambda/2$, these instants are the roots of $2\, e^{-a^2}\, e^{-\tau^2} \sinh(2a\tau) = \omega_0 T_0/N_W$, a transcendental equation that, unlike the case $\Lambda = 0$, cannot be reduced to the Lambert W function. They are obtained in general by a standard root search, but become explicit in the two limiting regimes (see below). The phase offset and the interference law are unchanged:

$$\Delta\varphi_T(\omega_0) = \omega_0(t_2 - t_1) + \varphi_X(t_2) - \varphi_X(t_1),$$

$$I(\omega_0) = 2\left[1 - \sin\Delta\varphi_T(\omega_0)\right]. \tag{22}$$

For $\Lambda \ll 1$, $\sinh(2a\tau) \simeq 2a\tau$ and the results of Section 3 are recovered. In the opposite limit, which we call complete walk-off, the relative delay $\Lambda T_0$ accumulated along the fiber is much larger than the pump duration: the pump enters, crosses and leaves the seed time window within the fiber. The leading and trailing edges of the walk-off window then act independently. Since the overlap between the two lobes of $\delta\omega$ decreases as $\exp(-2\Lambda\tau)$, this regime is reached in practice for $\Lambda \gtrsim 3$. The two frequency lobes no longer overlap and the positive lobe reduces to a single Gaussian, $N_W\, P(t - \Lambda T_0/2)/T_0$. The interfering instants are then given in closed form:

$$t_{1,2} = \frac{\Lambda T_0}{2} \mp T_0\, s(\omega_0), \qquad s(\omega_0) = \sqrt{\ln\left(\frac{N_W}{\omega_0 T_0}\right)}, \tag{23}$$

and so is the total phase offset:

$$\Delta\varphi_T(\omega_0) = 2\omega_0 T_0\, s(\omega_0) - \sqrt{\pi}\, N_W\, \mathrm{erf}\left[s(\omega_0)\right]. \tag{24}$$

For $N_W = 10$ rad, these expressions reproduce the numerically computed instants to within $10^{-3}\ T_0$ for $\Lambda = 4$, and to within $0.04\ T_0$ for $\Lambda = 3$, the largest deviation affecting $t_1$ at low frequency. Combined with the extrema conditions, they give the saturated spectrum without any numerical root search: for $N_W = 10$ rad, the outermost peak is predicted at $\omega_M\ T_0 = 7.66$, against 7.63 for the exact spectrum.

The extrema conditions of Section 3 hold as well. Since $\Delta\varphi_T$ now spans $[-\varphi_X(0), 0]$, the number of maxima per side becomes $N = \lfloor \varphi_X(0)/(2\pi) + 3/4 \rfloor$. The plateau phase, rather than $B_X$, sets the number of fringes.

Figure 7 compares the model with the exact spectrum for $\Lambda = 2$ and $\Lambda = 4$ at $N_W = 10$ rad. As without walk-off, the outer fringes are accurately reproduced, and the deviation is confined to the lowest frequencies. The explicit expressions of the complete-walk-off limit are indistinguishable from the numerical roots for $\Lambda = 4$ [Fig. 7(b)], whereas for $\Lambda = 2$ they shift the fringes, the two frequency lobes still overlapping [Fig. 7(a)].

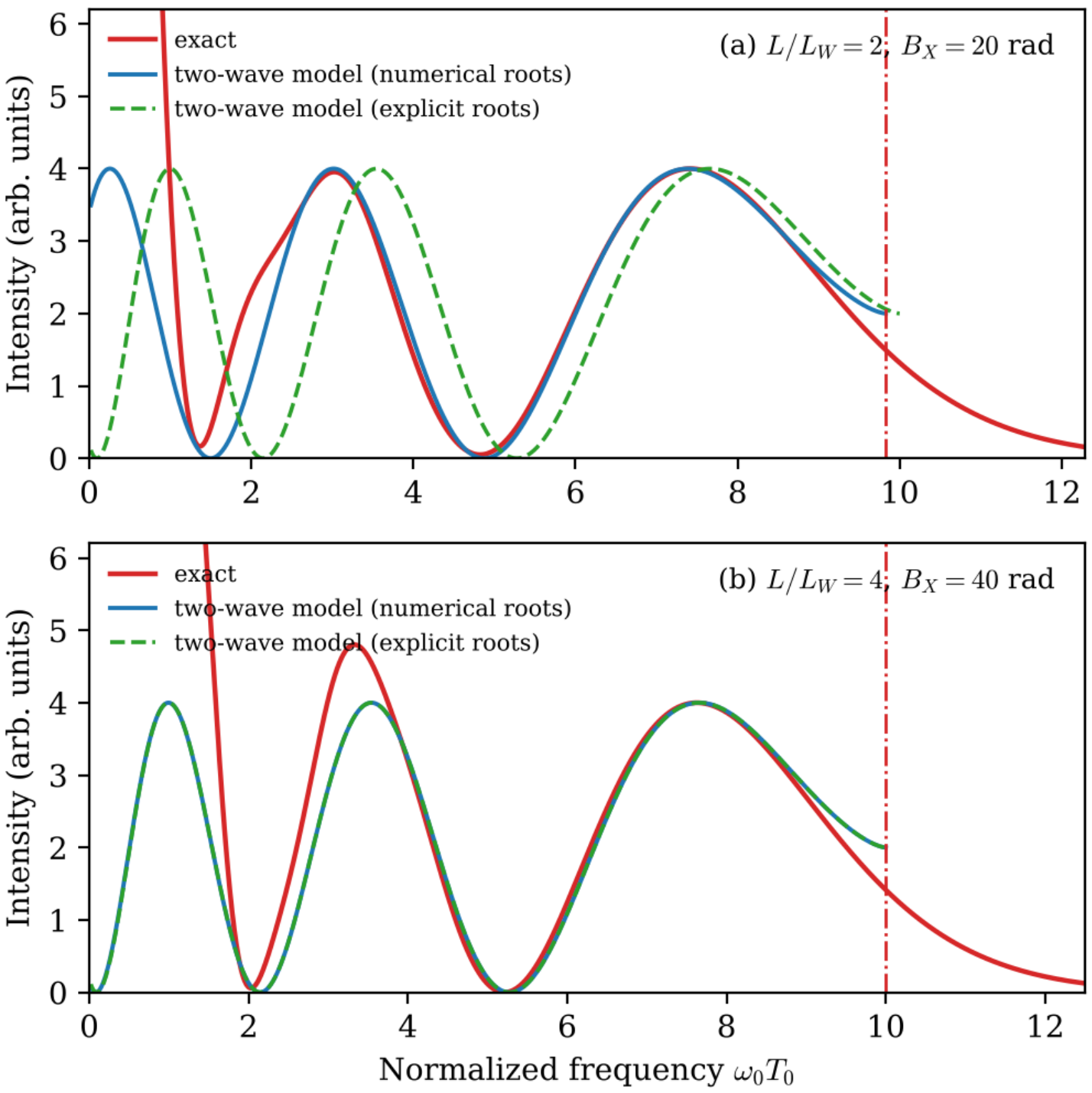

**Fig. 7.** Modulated seed spectrum (red) and two-wave predictions for $N_W = 10$ rad, with the interfering instants found numerically (blue, solid) or given by the explicit complete-walk-off expressions (green, dashed): (a) $L/L_W = 2$ ($B_X = 20$ rad), (b) $L/L_W = 4$ ($B_X = 40$ rad). Red dashed-dotted line: $\omega_m$. The exact spectra are scaled as in Fig. 2.

### *6.3 Outermost peak and saturation of the spectrum*

The simplified analysis of Section 4 only requires the curvature of $\delta\omega(t)$ at its maximum. For an arbitrary profile, it gives

$$\omega'_M = \omega_m - \left(\frac{3\pi}{8}\right)^{2/3} \left(\frac{\left|\delta\omega''(t_m)\right|}{2}\right)^{1/3}, \tag{25}$$

which reduces to the result of Section 4 for $\Lambda = 0$. In the complete walk-off limit defined in Section 6.2 ($\Lambda \gtrsim 3$), each lobe is a Gaussian of height $N_W/T_0$ and curvature $2N_W/T_0^3$, so that

$$\omega'_{M,\infty} = \frac{N_W}{T_0}\left[1 - \left(\frac{3\pi}{8N_W}\right)^{2/3}\right]. \tag{26}$$

Using $N_W = B_X L_W/L$, this reads explicitly in terms of the XPM phase $B_X$ and of the walk-off length $L_W$:

$$\begin{aligned} \omega'_{M,\infty} &= \frac{B_X L_W}{L T_0}\left[1 - \left(\frac{3\pi L}{8 B_X L_W}\right)^{2/3}\right] \\ &= \frac{\gamma_X P_p}{|d|}\left[1 - \left(\frac{3\pi |d|}{8\gamma_X P_p T_0}\right)^{2/3}\right]. \end{aligned} \tag{27}$$

Since $B_X$ grows linearly with $L$, the ratio $B_X L_W/L$ does not depend on the fiber length: the last form, written with the physical parameters only, makes explicit that the saturated position of the outermost peak is set by the pump peak power, the group-velocity mismatch and the pump duration.

Figure 8 shows the evolution of the spectrum with the fiber length. The fringes first spread as in the walk-off-free case. Beyond $L \approx 2.5\ L_W$, the pump has fully crossed the seed and the spectrum freezes.

Once the plateau phase exceeds about $3\pi$, both the two-wave model and its simplified version predict the outermost peak to within 3%, and to within 0.5% in the saturated regime. For $L = 0.5\ L_W$, the plateau phase of 4.9 rad is too small for a fringe pattern to form, and the model fails, as it does without walk-off at low $B_X$.

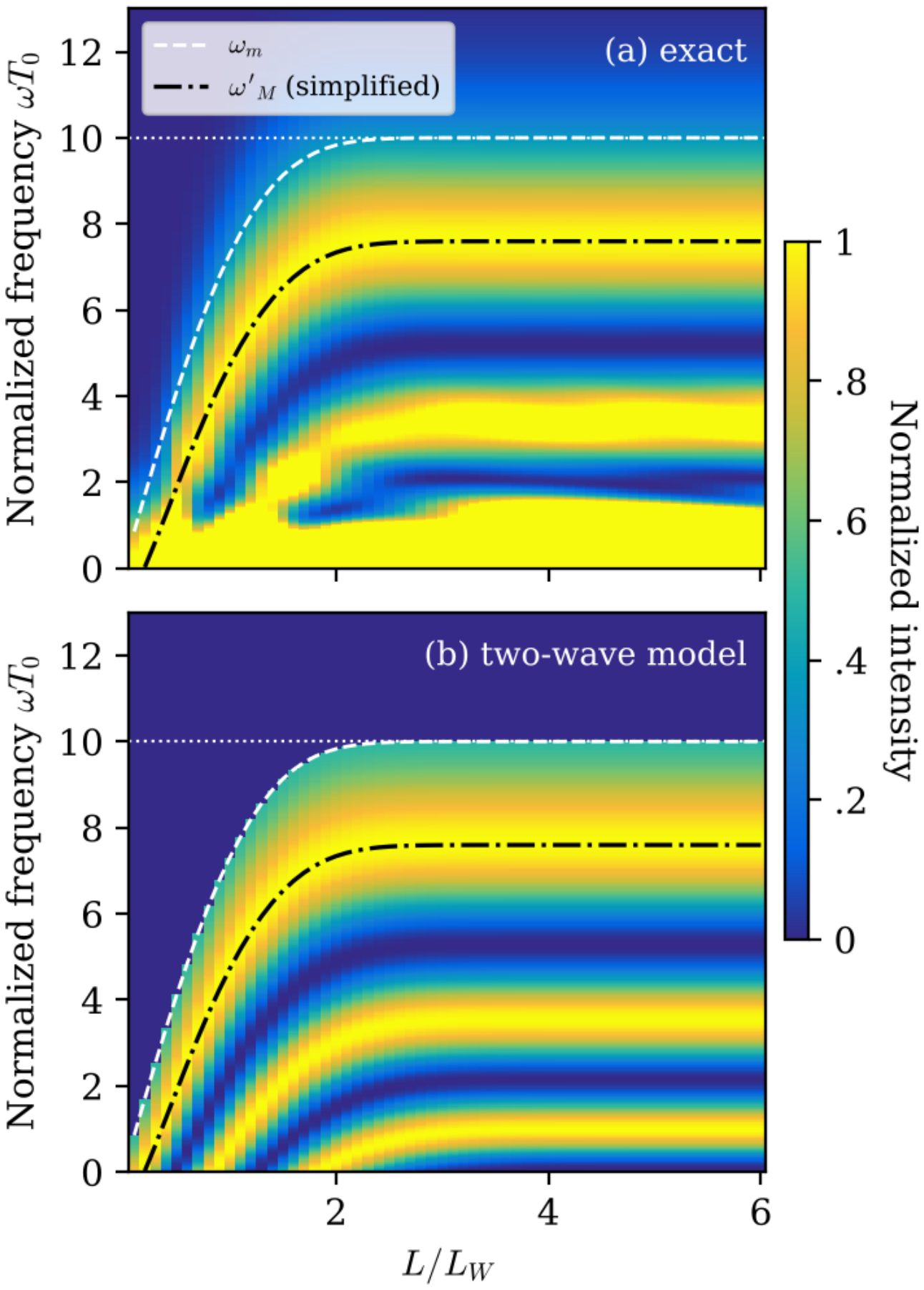

**Fig. 8.** Evolution with $L/L_W$ of (a) the exact modulated spectrum and (b) the two-wave prediction for $N_W = 10$ rad. White dashed line: $\omega_m$. Black dashed-dotted line: simplified prediction $\omega'_M$. White dotted line: saturated excursion $N_W/T_0$. Each spectrum is normalized to its maximum above 0.4 $\omega_m$; the color scale gives the normalized intensity.

### *6.4 Hyperbolic-secant pump*

With a hyperbolic-secant pump, the walk-off average of the pump profile is elementary. The XPM phase on the seed becomes a difference of hyperbolic tangents, as derived analytically by Manassah for a probe pulse [19,30]:

$$\varphi_X(t) = N_W\left[\tanh\left(\frac{t}{T_0}+\frac{\Lambda}{2}\right)-\tanh\left(\frac{t}{T_0}-\frac{\Lambda}{2}\right)\right], \tag{28}$$

with a plateau phase $\varphi_X(0) = 2N_W \tanh(\Lambda/2)$. In the complete walk-off limit, each lobe of $\delta\omega$ reduces to $N_W\,\mathrm{sech}^2(t/T_0 \mp \Lambda/2)/T_0$, of height $N_W/T_0$. The interfering instants and the phase offset are then explicit:

$$t_{1,2} = \frac{\Lambda\, T_0}{2} \mp T_0\ \mathrm{atanh}\sqrt{1-\frac{\omega_0\ T_0}{N_W}},$$

$$\Delta\varphi_T(\omega_0) = 2\,\omega_0\,T_0\,\operatorname{atanh}\sqrt{1-\frac{\omega_0\,T_0}{N_W}} - 2\,N_W\sqrt{1-\frac{\omega_0\,T_0}{N_W}}. \tag{29}$$

Since the curvature of a $\mathrm{sech}^2$ lobe at its maximum, $2N_W/T_0^3$, equals that of a Gaussian lobe, the saturated frequency excursion $\omega_{m,\infty} = \gamma_X P_p/|d|$ and the simplified law $\omega'_{M,\infty} = (N_W/T_0)[1 - (3\pi/8N_W)^{2/3}]$ are the same for both pump shapes: in the saturated regime, the outermost peak depends only on the pump peak power, the group-velocity mismatch and the pump duration. For $N_W = 10$ rad and $\Lambda = 4$, the explicit two-wave model places the outermost peak at $\omega T_0 = 7.68$ and the simplified law at 7.60, against 7.58 for the exact spectrum. Figure 9 illustrates these results: the chirp lobes of the two pump shapes share the same height and nearly the same shape around their maxima, and the explicit two-wave model reproduces the outer fringes of the saturated spectrum.

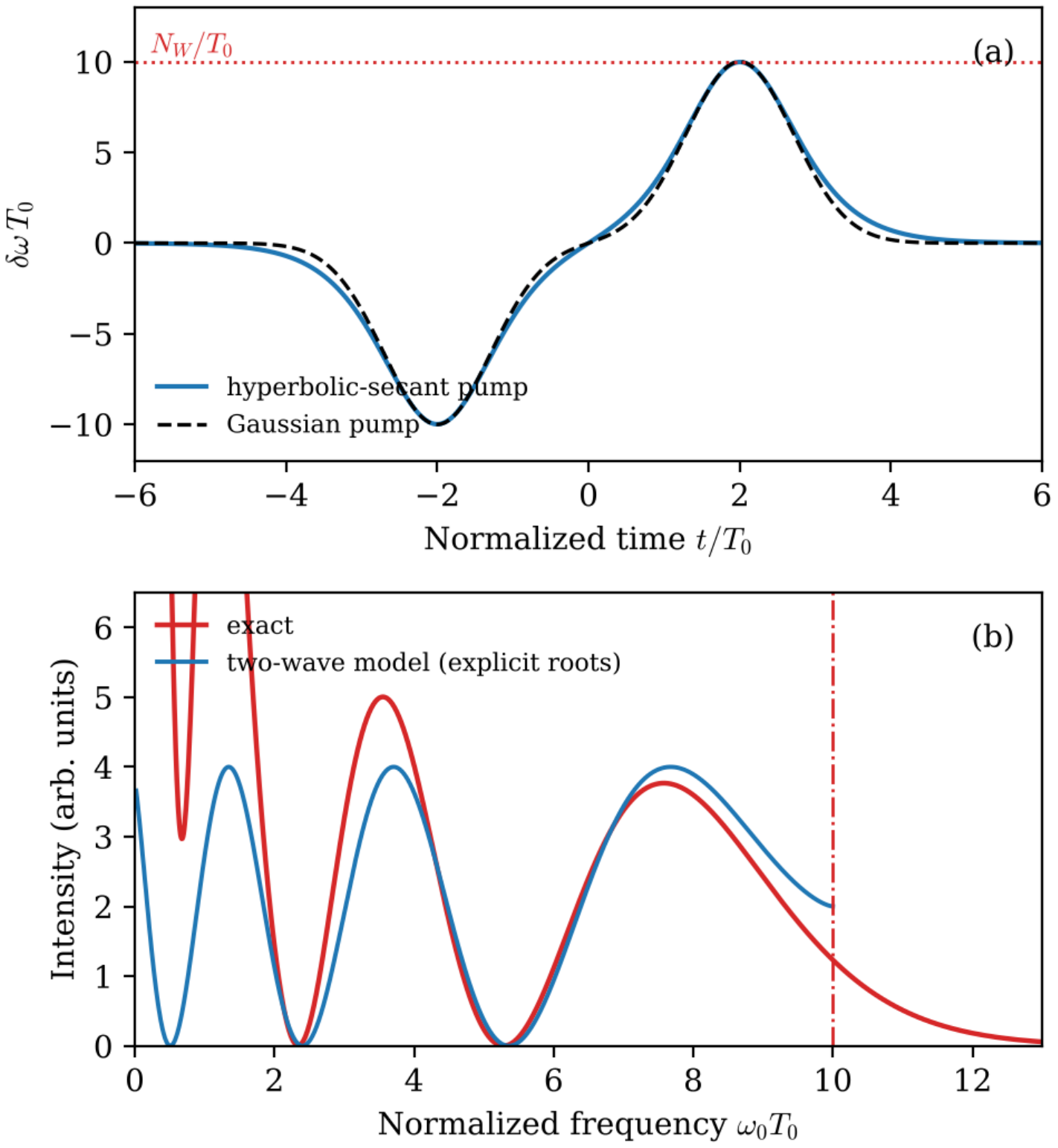

**Fig. 9.** Complete walk-off with a hyperbolic-secant pump, $N_W = 10$ rad and $L/L_W = 4$. (a) Instantaneous frequency of the seed for hyperbolic-secant (blue) and Gaussian (black dashed) pumps; dotted line: saturated excursion $N_W/T_0$. (b) Modulated seed spectrum (red) and two-wave prediction with the explicit interfering instants (blue); red dashed-dotted line: $\omega_m \simeq N_W/T_0$. The exact spectrum is scaled as in Fig. 2.

## 7. Limits of the approach

The two-wave model loses accuracy in two spectral regions, at the center and at the outer edge of the spectrum.

As $\omega_0$ tends to zero, the instant $t_2$ moves into the wing of the pump, where $\delta\omega(t)$ flattens out [Fig. 1(b)]. The contribution of $t_2$ is then no longer that of an isolated stationary point: it merges with the long region of nearly constant phase located far from the pump. The exact spectrum $S_X(\omega)$ accordingly rises steeply near $\omega = 0$ [Fig. 2(a)], and the innermost extrema are less accurately predicted (2.45 versus 2.88 for the first maximum at $B_X = 20$ rad). In the SPM case, this contribution is weighted by $\sqrt{P(t_2)}$ and vanishes, which explains why the problem does not arise in [22]. This region is the spectral counterpart of the residual line excluded in Section 2.

As in [22], the model underestimates the amplitude of the outermost peak and cannot describe the decreasing wing beyond $\omega_m$. Both effects stem from the failure of the lowest-order stationary-phase approximation in the vicinity of $\omega_m$, where the two stationary points coalesce [24]. The amplitude error is, however, smaller than in SPM [Figs. 2(a) and 2(b)], because the two waves keep equal amplitudes up to $\omega_m$. The limitation on the tail is intrinsic to the model: its predictions are restricted to frequencies below $\omega_m$, where two real interfering instants exist, whereas the outermost peak extends beyond $\omega_m$. This tail could be captured with a uniform Airy approximation, in which the two coalescing stationary points are treated jointly by mapping the phase onto a cubic, so that the spectrum near and beyond $\omega_m$ is expressed with the Airy function and its derivative.

Finally, the analysis neglects the dispersion of both waves and fiber loss. In the presence of loss, the walk-off window of Section 6 becomes exponentially weighted, which breaks the symmetry of the phase profile and of the spectrum; this weighted phase was derived for a CW probe in the context of wavelength-division multiplexed links [31]. Dispersion would first modify the temporal profile of the pump during propagation, leading either to its compression in the anomalous dispersion regime, or to its flattening associated with the wave-breaking process in the normal regime [1], the latter reducing the XPM-induced chirp [4]. The XPM phase imprinted on the seed would then no longer be proportional to the input pump profile. Dispersion would also act on the seed itself: once phase-modulated, the seed can undergo wave breaking [18] or, depending on the sign of dispersion and of the imprinted chirp, a rarefaction of the wave [32,33]. In long dispersive links, the nonlinear interaction is mostly confined to the first walk-off lengths, after which dispersion converts the imprinted phase into intensity fluctuations of the probe [31]. These effects lie beyond the dispersionless framework considered here.

## 8. Conclusion

We have applied the spectral-interference description of SPM [22] to a CW seed phase-modulated through XPM by a Gaussian pump, in the absence of dispersion and walk-off. The seed acquires the same temporal phase as a pulse undergoing SPM, so that the interfering instants and their phase offset are unchanged. Since the seed amplitude is constant, the two interfering waves carry equal weights and the spectral pattern follows the parameter-free law $I(\omega_0) \propto 1 - \sin \Delta\varphi_T(\omega_0)$.

This model predicts the positions of the outer spectral extrema to within about 1% and explains the nearly full contrast of the XPM pattern, in contrast with SPM. A simplified analysis provides the closed-form position of the outermost peak, $\omega'_M \simeq \omega_m(1 - 1.56\, B_X^{-2/3})$. The same picture holds for a hyperbolic-secant pump, for which the interfering instants are even explicit, as roots of a cubic equation. Since the curvature of the chirp at its maximum equals $4\omega_m/T_0^2$ for both pump shapes, the outermost-peak law takes the same form in terms of $\omega_m$ and $T_0$, the prefactor becoming 1.67 when expressed with $B_X$. The model fails near the center of the spectrum, where the wings of the pump leave a region of nearly constant phase, and it underestimates the amplitude of the outermost peak.

The approach extends directly to a group-velocity mismatch between pump and seed. The XPM phase then becomes the pump profile averaged over the walk-off window, which keeps the spectrum symmetric. The frequency excursion saturates at $\gamma_X P_p/|d|$, and the spectrum freezes beyond about 2.5 walk-off lengths. The number of fringes is then set by the plateau phase $\sqrt{\pi}\, \gamma_X P_p L_W$, and the outermost peak follows the closed-form law $\omega'_{M,\infty} = (N_W/T_0)[1 - (3\pi/8N_W)^{2/3}]$, which is shared by Gaussian and hyperbolic-secant pumps, the latter giving an analytical phase in the presence of walk-off [19,30]. Several extensions follow naturally. An initial delay between pump and seed would leave a single edge of the walk-off window active, producing a one-sided, frequency-shifted spectrum, in line with the partial and complete collisions described by Alfano et al. [29]. Fiber loss or gain would weight the walk-off window exponentially and break the spectral symmetry while keeping an analytical phase. A pulsed seed would restore unequal weights between the two waves and bridge the present results with the SPM case [22], whereas a seed much shorter than the pump would lose the fringes [4]. Other bell-shaped pumps, such as super-Gaussian profiles, still reach each frequency at two instants and should obey the same full-contrast law, only the fringe positions and the prefactor of the outermost peak differing. A parabolic pump, which imprints a linear chirp and reaches each frequency only once, would by contrast suppress the two-wave interference. Finally, owing to the space–time analogy, the same approach could be extended to the spatial domain, where cross-phase modulation from an intense beam induces focusing, deflection and an oscillatory wing on a weak co-propagating beam [34]. This wing was interpreted as the interference between two portions of the probe deflected in the same direction, the crossing angle between the beams playing the role of walk-off, which is precisely the two-wave picture developed here.

**Funding.** No funding.

**Acknowledgment.** The author warmly thanks his colleagues for fruitful discussions, in particular F. Chaussard and S. Boscolo, who contributed to the initial work [22].

**Disclosures.** The author declares no conflicts of interest.

**Data availability.** Data underlying the results presented in this paper are not publicly available at this time but may be obtained from the author upon reasonable request.